\documentclass[journal]{IEEEtran}
\IEEEoverridecommandlockouts
\usepackage{cite}
\usepackage{amsmath,amssymb,amsfonts}
\usepackage{algorithmic}
\usepackage{graphicx}
\usepackage{textcomp}
\usepackage{xcolor}
\usepackage{url}
\usepackage{hyperref}
\usepackage{tikz}
\newcommand{\degC}{\ensuremath{^{\circ}\mathrm{C}}}
\usepackage{booktabs}
\usepackage{float}
\usepackage{placeins}
\usepackage{graphicx}
\usepackage{orcidlink} \hypersetup{hidelinks} \usepackage{needspace}

\renewcommand{\IEEEauthorrefmark}[1]{\textsuperscript{#1}}

\begin{document}

\title{Temperature-Based Predictive Workload Distribution in Data Centers}
\author{
\IEEEauthorblockN{
Suraj Datta\IEEEauthorrefmark{1}\orcidlink{0009-0001-9988-463X},
Zheng Liu\IEEEauthorrefmark{2}\orcidlink{0000-0003-4869-8893}
}

\IEEEauthorblockA{
\IEEEauthorrefmark{1}\textit{Department of Computer and Information Science}\\
\IEEEauthorrefmark{2}\textit{Department of Industrial and Manufacturing Systems Engineering}\\
\textit{College of Engineering and Computer Science}\\
\textit{University of Michigan-Dearborn, Dearborn, MI 48128, USA}
}
}

\maketitle

\begin{abstract}
In data centers, graphics processing units (GPUs) operating at different temperatures can complete the same workload at different times. Higher temperatures can cause GPUs to reduce their clock frequency or pause computation, increasing the workload's overall completion time. This research proposes a predictive, temperature-based scheduling algorithm that distributes batches of independent, double-precision general matrix multiplication (GEMM) tasks among GPUs based on their initial temperatures and predicted performance. A two-node thermal model simulates temperature changes in the silicon die and cooling assembly. We evaluated two thermal control methods, the maximum junction temperature limit (hard limit) and thermal throttling. The hard limit pauses the computation once the GPU reaches 95~\degC, while thermal throttling gradually reduces the clock frequency starting at 90~\degC. Three optimization algorithms, greedy, genetic algorithm, and particle swarm optimization, were compared against uniform allocation and thermal headroom allocation. We performed simulations using 6, 10, 20, and 200 GPUs across ten different initial temperature configurations. We also measured the computational overhead of each algorithm. Compared with uniform allocation, the proposed greedy algorithm reduced average execution time by 3.41\% - 3.59\% under the hard limit and 2.38\% - 2.56\% under thermal throttling for workloads averaging 60 GEMM tasks per GPU. The results show that predictive workload distribution can reduce overall computation time while holding GPU temperatures within allowable limits.
\end{abstract}

\begin{IEEEkeywords}
Data center thermal management, workload allocation, scheduling, optimization
\end{IEEEkeywords}

\section{Introduction}

Two graphics processing units (GPUs) can receive the same amount of work and finish at different times. If one GPU starts warmer, it may reach a temperature limit sooner and run at a lower clock frequency for longer. The entire batch must wait for the last GPU to finish. General matrix multiplication (GEMM) lets us study this effect. By fixing the dimensions of the matrix and numerical precision, we can vary the number of products each GPU receives while keeping the work per product constant. 

Schedulers can divide work before execution or rebalance it as computation proceeds. Anastasiadis et al. developed a static schedule that coordinated computation and data transfers for dense matrix multiplication~\cite{uncut}. John et al. improved load balance during multiplication of block sparse matrices by moving queued tasks between GPUs~\cite{sharing}.

Temperature can change an initially balanced schedule. Ko and Mun observed temperature differences between GPUs in the same node that varied with workload~\cite{komun}. K\"ohler studied how cooling affected clock frequency during matrix sign computations on Tesla K20m GPUs~\cite{koehler}. \v{S}pe\v{t}ko et al. measured clock frequency, power, and temperature across two generations of GPU servers~\cite{spetko}. When a GPU reaches a thermal threshold, its controller can lower the clock to limit further heating~\cite{nvml}. This feedback protects the device but leaves its assigned work in place.

Thermal headroom is the difference between a GPU's maximum allowable junction temperature and its current die temperature. Two identical GPUs can have the same thermal headroom at dispatch, even if one has a warmer heat sink. The smaller temperature difference between the die and the warmer heat sink reduces the rate of heat transfer from the die~\cite{skadron}. Under the same load, the GPU with the warmer heat sink may complete fewer GEMM tasks before its clock frequency drops.

Researchers have used thermal information to guide both workload placement and clock selection. Arai et al. split matrix computations between two GPU servers to maintain a target temperature and reuse waste heat~\cite{arai}. Lu and Wang adjusted job placement and GPU operating settings to process more tasks in less time during language model inference~\cite{luwang}. Price et al. studied how temperature, frequency, and voltage affected performance per watt~\cite{price}. Menear showed that task information can help select a GPU frequency that saves energy before the task begins.~\cite{menearclock}.

For a batch of independent GEMM tasks assigned before execution, the scheduling challenge is to minimize the time the last GPU finishes. Assigning extra tasks to a cooler GPU can slow it down and make it finish last. However, a short batch may finish before any GPU slows down. Therefore, the initial temperature difference alone cannot show that an uneven split saves time. Any reduction in execution time must also exceed the additional time spent planning the allocation.

We developed a predictive scheduler that distributes GEMM tasks among GPUs based on their starting temperatures to minimize the overall completion time. The scheduler predicts that each GPU's die temperature, clock frequency, and processing rate will change during execution. Before execution begins, it assigns each task to the GPU predicted to finish it first, accounting for the workload already assigned. We compared this method with uniform allocation, thermal headroom allocation, a genetic algorithm, and particle swarm optimization. We conducted simulations under two scenarios: a maximum junction temperature limit and a thermal throttling zone. We also measured the time required for prediction and optimization to determine when the time saved by optimized workload distribution outweighs the time required to perform the optimization.

\section{Method}
\subsection{Physical and Thermal Parameters of the Simulated GPU}

Each simulated GPU consists of a silicon die at temperature $T_d$ and a thermal management system at temperature $T_s$. In a physical GPU, the thermal management system consists of multiple components. Heat generated by the silicon die passes through these components in several stages before dissipating into the surrounding air at temperature $T_a$.

\begin{figure}[htbp]
\centering

\begin{tikzpicture}[
    x=1cm,
    y=1cm,
    font=\footnotesize,
    >=stealth,
    block/.style={
        draw=black!65,
        rounded corners=1.5pt,
        minimum height=1.02cm,
        align=center,
        inner sep=3pt
    }
]

\definecolor{dieblue}{HTML}{19559D}
\definecolor{coolergreen}{HTML}{008378}

\node[block, fill=dieblue!8, minimum width=1.52cm]
(die) at (0,0)
{Die\\$T_d,\ C_d$};

\node[block, fill=coolergreen!9, minimum width=1.65cm]
(tms) at (3,0)
{Thermal Management\\System\\$T_s,\ C_s$};

\node[block, fill=black!4, minimum width=1.42cm]
(ambient) at (5.95,0)
{Ambient\\$T_a$};

\draw[->, thick]
(-1.64,0) -- node[above] {$P$} (die);

\draw[->, thick]
(die) -- node[above] {$R_d$} (tms);

\draw[->, thick]
(tms) -- node[above] {$R_s$} (ambient);

\node[font=\scriptsize] at (0,-0.90)
{0.45 J/K};

\node[font=\scriptsize] at (3,-0.90)
{140 J/K};

\node[font=\scriptsize] at (5.95,-0.90)
{25~$^{\circ}$C};

\end{tikzpicture}

\caption{Sketch of heat transfer from the GPU die through the thermal management system to the ambient air.}
\label{fig:thermal_model}

\end{figure}
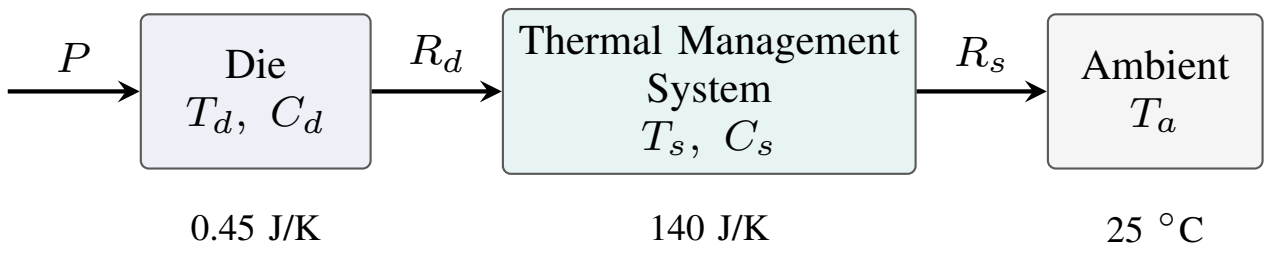

To simplify the simulation, we combine the individual components of the thermal management system into a single thermal node with an effective temperature $T_s$ and thermal capacitance $C_s$, as illustrated in Fig.~\ref{fig:thermal_model}.

Board power $P$ is measured in watts, equivalent to joules per second~\cite{nist}. Using the entire board power as the heat source for the silicon die may overestimate heat produced within the die because other board components also consume power.

We calculate the rate of temperature change of the silicon die and the thermal management system based on the net heat flow in each component, as shown in Eqs.~\eqref{eq:die} and~\eqref{eq:sink}.

\begin{align}
 C_d\dot{T}_d &= P-\frac{T_d-T_s}{R_d}
 \label{eq:die}\\
 C_s\dot{T}_s &= \frac{T_d-T_s}{R_d}
 -\frac{T_s-T_a}{R_s}
 \label{eq:sink}
\end{align}

where $C_d$ and $C_s$ represent the thermal capacitances of the silicon die and thermal management system, respectively, measured in J/K. The thermal resistances $R_d$ and $R_s$ describe heat transfer from the die to the cooling assembly and from the cooling assembly to the surrounding air, respectively, measured in K/W. The terms $\dot{T}_d$ and $\dot{T}_s$ represent the rates of temperature change.

The silicon die is modeled as a flat layer of uniform thickness. Given the die area $A$, thickness $h$, density $\rho$, specific heat capacity $c_p$, and thermal conductivity $k_{\rm Si}$, the mass, thermal capacitance, and thermal resistance are shown in Eq. ~\eqref{eq:geometry}.

\begin{equation}
\begin{aligned}
V &= Ah \qquad m = \rho V\\
C_{\rm geom} &= mc_p \qquad
R_d = \frac{h}{k_{\rm Si}A}
\end{aligned}
\label{eq:geometry}
\end{equation}

The NVIDIA Tesla K20 has a reported die area of 551~mm$^2$~\cite{chi}. Following Skadron et al.~\cite{skadron}, we assume a die thickness of 0.5~mm and a thermal conductivity of 100~W/(m$\cdot$K). The density of silicon is 2329.002~kg/m$^3$~\cite{henins}, and its
specific heat capacity is 711.78~J/(kg$\cdot$K) at 298.15~K~\cite{silicon}.
Substituting these values into Eq.~\eqref{eq:geometry}, we can obtain a silicon die volume of 275.5~mm$^3$, a mass of 0.64164~g, a thermal capacitance of 0.4567~J/K, and a thermal resistance of 0.00907~K/W.

For simulation, we approximate the die thermal capacitance as $C_d=0.45$~J/K, approximately 1.47\% below the calculated value. We set the cooling assembly thermal capacitance to $C_s=140$, adapted from the convection capacitance of 140.4 J/K used in Han and Koren’s processor thermal model~\cite{han}.

The ambient temperature is 25~$^{\circ}$C and assume a total thermal resistance of 0.365~K/W between the silicon die and the surrounding air through the thermal management system. We also vary the total thermal resistance by $\pm10\%$ to evaluate its effect on batch completion time. Since the two thermal resistances are connected in series, we calculate $R_s$, the thermal resistance between the thermal management system and the surrounding air using, Eq.~\eqref{eq:cooling_resistance}.

\begin{equation}
\begin{aligned}
R_s &= R_{\mathrm{total}}-R_d = 0.35593~\mathrm{K/W} \\
\end{aligned}
\label{eq:cooling_resistance}
\end{equation}

Table~\ref{tab:thermal_parameters} summarizes the physical and thermal parameters used in the simulation, including their sources and derived values.

\begin{table}[h]
\caption{Physical and thermal parameters of the simulated GPU.}
\label{tab:thermal_parameters}
\centering
\footnotesize
\renewcommand{\arraystretch}{1.2}
\begin{tabular*}{\columnwidth}
{@{\extracolsep{\fill}}lrl@{}}
\toprule
\textbf{Parameter} & \textbf{Value} & \textbf{Basis} \\
\midrule
Die area $A$
& 551 mm$^2$ & \cite{chi} \\

Die thickness $h$
& 0.5 mm & \cite{skadron} \\

Silicon density $\rho$
& 2329.002 kg/m$^3$ & \cite{henins} \\

Specific heat $c_p$
& 711.78 J/(kg$\cdot$K) & \cite{silicon} \\

Thermal conductivity $k_{\rm Si}$
& 100 W/(m$\cdot$K) & \cite{skadron} \\

\midrule
Die volume $V$
& 275.5 mm$^3$ & Calculated \\

Die mass $m$
& 0.64164 g & Calculated \\

Calculated die capacitance $C_{\rm geom}$
& 0.4567 J/K & Calculated \\

Die thermal resistance $R_d$
& 0.00907 K/W & Calculated \\

Cooling system thermal resistance $R_s$
& 0.35593 K/W & Calculated \\

\midrule
Simulated die capacitance $C_d$
& 0.45 J/K & Approximated \\

Cooling system capacitance $C_s$
& 140 J/K & \cite{han} \\

Total thermal resistance $R_{\rm total}$
& 0.365 K/W & Assumed \\

Ambient temperature $T_a$
& 25~$^{\circ}$C & Assumed \\

\bottomrule
\end{tabular*}
\end{table}

At the beginning of the simulation ($t=0$ s), we assign an initial die temperature to each GPU. We assume steady heat flow through both thermal resistances before execution; we calculate the initial temperature of the thermal management system using Eq.~\eqref{eq:init}.

\begin{equation}
 T_s(0)=T_a+[T_d(0)-T_a]\frac{R_s}{R_d+R_s}
 \label{eq:init}
\end{equation}

Thus, a warm die starts with a higher initial temperature, and the control gives all thermal management systems the same initial temperature.
As the GPU temperature increases, its clock frequency may decrease to reduce power consumption and heat generation. Reducing clock frequency also affects the GPU's computational performance. Table~\ref{tab:clock} summarizes the relationship between clock frequency, power consumption, and computational performance used in the simulation.

\begin{table}[h]
\caption{Simulated GPU clock states and temperature thresholds.}
\label{tab:clock}
\centering\footnotesize
\begin{tabular*}{\columnwidth}{@{\extracolsep{\fill}}rrrl@{}}
\toprule
Clock (MHz)&Power (W)&Rate (GFLOP/s)&Entry condition\\
\midrule
758&218.0&1075.18&Initial active state\\
705&190.0&1000.00&90~\degC\\
666&170.5&940.00&91~\degC\\
640&157.5&910.00&92~\degC\\
614&144.5&870.00&93~\degC\\
324&16.0&0.00&95~\degC{} pause\\
\bottomrule
\end{tabular*}
\end{table}

Table~\ref{tab:clock} shows the clock frequencies used in the simulation. At the maximum junction temperature limit, the GPU performs calculations at 758 MHz, while thermal throttling reduces its operating frequency as temperature increases. Both methods use the 324~MHz clock state during cooling pauses~\cite{ge}. During this period, the GPU consumes 16~W and performs no GEMM calculations. We include the cooling time in the total completion time.

The power consumption values at 758 and 705~MHz and the idle power consumption~\cite{ge}. For the remaining active clock frequencies, we estimate the power consumption using $P=190+0.5(f-705)$, where $f$ is the clock frequency in MHz. We assume a reference processing rate of 1000~Giga Floating Point Operations (GFLOP)/s at 705~MHz. The relative processing rates of 0.94, 0.91, and 0.87 at 666, 640, and 614 MHz, respectively~\cite{ge}. At 758~MHz, we multiply the reference processing rate by $758/705$ to avoid counting the slowdown already included in the reported average. The simulation excludes frequency reductions caused by power limits.

At fixed power, the solution of Eqs. \eqref{eq:die} - \eqref{eq:sink} has two exponential time constants, 4.07~ms and 49.99~s. The solver checks for an interior extremum, bisects each monotone interval to locate the first threshold crossing, and advances both temperatures to that event. The 0.1~s plot spacing does not limit this resolution.

\subsection{Workload Allocation}

Each simulated task represents a general matrix multiplication (GEMM) using 64-bit double-precision floating-point (FP64) arithmetic~\cite{dongarra}, as shown in Eq.~\eqref{eq:gemm}.

\begin{equation}
C \leftarrow \alpha A_1 A_2 + \beta C \quad \text{where } A_1,A_2,C \in \mathbb{R}^{n\times n}
\label{eq:gemm}
\end{equation}

We use $n=9600$, giving each matrix 9,600 rows and 9,600 columns. The scalars $\alpha$ and $\beta$ determine the contributions of the matrix product and the existing matrix $C$. The estimated computational workload per GEMM task is $W=1.769472\times10^{12}$ or $W=1769.472$~GFLOP, where one GFLOP represents one billion floating-point operations.

The simulation uses the processing rates listed in Table~\ref{tab:clock} to calculate the execution time for $k$ GEMM tasks with a total workload of $kW$.

We use Eq.~\eqref{eq:obj} to distribute a batch of GEMM tasks among the GPUs before execution. Our objective is to minimize the batch completion time while keeping each GPU within its temperature limit.

\begin{equation}
\begin{aligned}
 \min_{\mathbf{x}}\quad & M(\mathbf{x})=\max_{1\leq i\leq N} F_i(x_i)\\
 \text{subject to}\quad & \sum_{i=1}^{N}x_i=B,\quad x_i\in\mathbb{Z}_{\geq 0}\\
 &T_{d,i}(t)\leq T_{\max},\quad 0\leq t\leq M(\mathbf{x})
\end{aligned}
\label{eq:obj}
\end{equation}
where $B$ is the total number of GEMM tasks, and $N$ is the number of GPUs. The allocation vector $\mathbf{x}=(x_1,\ldots,x_N)$ represents the workload distribution, with $x_i$ denoting the number of tasks assigned to GPU $i$. The set $\mathbb{Z}_{\geq 0}$ restricts the task counts to nonnegative integers. The function $F_i(k)$ represents the predicted time required for GPU $i$ to complete $k$ consecutive tasks, with $F_i(0)=0$. The makespan $M(\mathbf{x})$ is the completion time of the last GPU to finish its assigned tasks. The term $T_{d,i}(t)$ represents the die temperature of GPU $i$ at elapsed time $t$, and $T_{\max}$ denotes the maximum allowable junction temperature.

The same maximum temperature limit is applied to all allocation methods. We assume that all input matrices are already stored in GPU memory, all GEMM tasks are identical and independent, and each GPU has an independent cooling system. Tasks are assigned before execution and remain on their assigned GPUs until completion. Execution is continuous, except during required cooling pauses.

We evaluated five workload allocation methods: two baselines and three optimization algorithms. Uniform allocation and thermal headroom allocation serve as baselines. We compare the proposed predictive greedy algorithm with the genetic algorithm (GA) and particle swarm optimization (PSO) to evaluate their effectiveness in minimizing workload completion time while satisfying thermal constraints. We also evaluate the computational overhead of each allocation method. 

Uniform allocation distributes the GEMM tasks as equally as possible among all available GPUs. If $B$ is not evenly divisible by $N$, each of the first $B\bmod N$ GPUs receives one additional task.

Thermal headroom allocation distributes the GEMM tasks in proportion to the difference between each GPU's initial die temperature and the maximum allowable junction temperature. We calculate the thermal headroom of GPU $i$ using Eq.~\eqref{eq:headroom}.

\begin{equation}
h_i=\max(0,T_{\max}-T_{d,i}(0))
\label{eq:headroom}
\end{equation}

GPUs with greater thermal headroom receive a larger share of the workload. We use the largest remainder method to distribute whole GEMM tasks among the GPUs and ensure that all $B$ tasks are assigned. If all GPUs have zero thermal headroom, we apply uniform allocation. Neither baseline method requires predictions of future GPU temperatures or completion times.

Pilla~\cite{pilla} introduced the OLAR algorithm to minimize the completion time of independent tasks distributed among heterogeneous computing devices. Our predictive greedy scheduler follows the same allocation principle and uses the thermal model to predict GPU completion times, accounting for clock frequency reductions and cooling pauses.

The greedy algorithm assigns each GEMM task to the GPU predicted to complete it first, accounting for the workload already assigned. The algorithm uses a minimum heap to store the predicted completion time of the next task for each GPU. After each assignment, the algorithm updates the predicted completion time of the selected GPU. If multiple GPUs have the same predicted completion time, the GPU with the lowest index is selected. This process continues until all $B$ tasks have been assigned. Given the precomputed completion time table, the greedy algorithm has a time complexity of $O(N+B\log N)$ and requires $O(N)$ additional memory.

To establish the optimality of the greedy algorithm, we calculate the maximum number of GEMM tasks that GPU $i$ can complete by time $t$ using Eq.~\eqref{eq:capacity}.

\begin{equation}
q_i(t)=\max\{k\in\{0,\ldots,B\}:F_i(k)\leq t\}
\label{eq:capacity}
\end{equation}
where $q_i(t)$ represents the computational capacity of GPU $i$ by time $t$, $k$ is the number of GEMM tasks, $B$ is the total number of tasks in the batch, and $F_i(k)$ is the predicted time required for GPU $i$ to complete $k$ tasks.

The entire batch can be completed by time $t$ if the combined computational capacity of all GPUs satisfies Eq.~\eqref{eq:feasibility}.

\begin{equation}
\sum_{i=1}^{N}q_i(t)\geq B
\label{eq:feasibility}
\end{equation}
where $N$ is the total number of GPUs and $\sum_{i=1}^{N}q_i(t)$ represents the maximum number of tasks that all GPUs can collectively complete by time $t$.

The minimum batch completion time is the smallest value of $t$ that satisfies Eq.~\eqref{eq:feasibility}. The greedy algorithm achieves this by selecting the $B$ earliest predicted task completion times across all GPUs. Since each GPU processes its tasks sequentially, selecting the $k$th task completion time also includes the preceding $k-1$ tasks on that GPU. Under the assumptions of our simulation, the greedy algorithm minimizes the time taken to calculate the batch of GEMM (makespan) defined in Eq.~\eqref{eq:obj}. We evaluate the time required for prediction and workload allocation separately.

The genetic algorithm (GA) uses tournament selection, arithmetic crossover, and mutation to improve workload allocation over successive generations~\cite{holland}. During mutation, the algorithm transfers up to four GEMM tasks between GPUs. The best allocation from each generation is retained for the next generation.

In particle swarm optimization (PSO), each particle represents a possible workload allocation. At each iteration, the particle adjusts its allocation based on the best allocation it has found and the best allocation found by the entire swarm~\cite{pso}.

Both GA and PSO convert their candidate allocations into whole numbers of GEMM tasks before calculating the batch completion time. Both algorithms start with the same set of 40 candidate allocations: one uniform allocation and 39 randomly generated allocations. Each algorithm evaluates 40 candidates over 80 iterations, resulting in 3,200 evaluations per trial, including duplicate allocations. Neither algorithm uses the allocation generated by the greedy algorithm.

\begin{table*}[t]
\caption{Simulated batch completion times and time savings under both thermal control methods.}
\label{tab:results}
\centering\footnotesize
\renewcommand{\arraystretch}{1.08}
\begin{tabular*}{\textwidth}{@{\extracolsep{\fill}}lrrrrrrrrr@{}}
\toprule
& & &\multicolumn{5}{c}{Simulated execution (s)} & \multicolumn{2}{c}{Time saved}\\
\cmidrule(lr){4-8}\cmidrule(l){9-10}
Rule & GPUs & GEMMs & Uniform & Headroom & Greedy & GA & PSO & Execution (\%) & Net (s)\\
\midrule
Hard & 6 & 360 & 111.232 & 186.508 & 107.345 & 107.345 & 107.345 & 3.49 & +3.878 \\
 & 10 & 600 & 111.232 & 190.787 & 107.234 & 107.269 & 107.399 & 3.59 & +3.983 \\
 & 20 & 1,200 & 111.232 & 186.655 & 107.434 & 108.301 & 109.991 & 3.41 & +3.768 \\
 & 200 & 12,000 & 111.232 & 186.672 & 107.416 & 111.232 & 111.232 & 3.43 & +3.516 \\
\addlinespace[2pt]
Hard & 6 & 300 & 91.306 & 151.611 & 87.584 & 87.584 & 87.584 & 4.08 & +3.714 \\
 & 10 & 300 & 54.228 & 89.306 & 51.200 & 51.309 & 51.383 & 5.58 & +3.021 \\
 & 20 & 300 & 24.686 & 42.460 & 24.686 & 24.686 & 24.686 & 0.00 & -0.007 \\
 & 200 & 300 & 3.291 & 4.114 & 3.291 & 3.291 & 3.291 & 0.00 & -0.008 \\
\midrule
Throttling & 6 & 360 & 108.129 & 180.655 & 105.363 & 105.363 & 105.363 & 2.56 & +2.762 \\
 & 10 & 600 & 108.129 & 185.526 & 105.443 & 105.443 & 105.476 & 2.48 & +2.679 \\
 & 20 & 1,200 & 108.129 & 181.244 & 105.550 & 106.191 & 106.983 & 2.38 & +2.565 \\
 & 200 & 12,000 & 108.129 & 180.844 & 105.517 & 108.129 & 108.129 & 2.42 & +2.482 \\
\addlinespace[2pt]
Throttling & 6 & 300 & 89.551 & 149.234 & 86.900 & 86.900 & 86.900 & 2.96 & +2.647 \\
 & 10 & 300 & 53.018 & 89.146 & 51.269 & 51.269 & 51.269 & 3.30 & +1.745 \\
 & 20 & 300 & 25.556 & 42.460 & 25.556 & 25.556 & 25.556 & 0.00 & -0.004 \\
 & 200 & 300 & 3.291 & 4.114 & 3.291 & 3.291 & 3.291 & 0.00 & -0.005 \\
\bottomrule
\end{tabular*}
\end{table*}

\section{Experimental Setup}

We simulated 6, 10, 20, and 200 GPUs with identical physical and thermal parameters but different initial temperatures. Table~\ref{tab:gemm_workloads} lists the two batch sizes for each GPU count. The first used a fixed batch of 300 GEMM tasks, while the second used a scaled batch of $60N$ GEMM tasks, where $N$ is the number of GPUs. 

\begin{table}[h]
\caption{Fixed and scaled GEMM workloads by GPU count.}
\label{tab:gemm_workloads}
\centering
\footnotesize
\setlength{\tabcolsep}{3pt}
\renewcommand{\arraystretch}{1.15}
\begin{tabular*}{\columnwidth}{@{\extracolsep{\fill}}rrrrr@{}}
\toprule
 & \multicolumn{2}{c}{Fixed batch ($B=300$)} & \multicolumn{2}{c}{Scaled batch ($B=60N$)} \\
\cmidrule(lr){2-3}\cmidrule(l){4-5}
GPUs ($N$) & Tasks & Mean per GPU & Tasks & Mean per GPU \\
\midrule
6   & 300 & 50  & 360    & 60 \\
10  & 300 & 30  & 600    & 60 \\
20  & 300 & 15  & 1,200  & 60 \\
200 & 300 & 1.5 & 12,000 & 60 \\
\bottomrule
\end{tabular*}
\end{table}

Ten initial GPU die temperatures were selected per GPU: 35, 41, 48, 54, 61, 67, 74, 79, 83, and 87~\degC. These temperatures were distributed in ten experimental cases, labeled C01 through C10. Each case contained six distinct initial temperatures, which were rotated between cases to ensure that every GPU experienced all ten temperatures once.

For each experimental case $c=0,\ldots,9$ and GPU $i=0,\ldots,N-1$, the initial temperature was selected from the ordered temperature list using the index $(c+(i\bmod 6))\bmod 10$. For scenarios containing more than six GPUs, the six initial temperatures were repeated across the remaining GPUs. With 200 GPUs, the first two temperatures were assigned to 34 GPUs each, while the remaining four temperatures were assigned to 33 GPUs each. We evaluated all workload allocation methods under the same initial temperature conditions.

We implemented the simulations using Python on an x86-64 Linux system. And we measured the time required to generate the prediction table separately from the time required to allocate the workload. Each prediction table contains the estimated completion times $F_i(0),\ldots,F_i(B)$ for every GPU, resulting in $N(B+1)$ entries. GPUs with identical initial thermal conditions share the same calculated completion times to reduce computational overhead.

We generated 160 prediction tables across four GPU configurations, two workload sizes, ten initial temperature cases, and two thermal control scenarios.
For each experimental configuration, we ran each allocation method once as a warm-up, followed by 30 timed trials. We rotated the execution order of the five methods to reduce timing bias. GA and PSO used identical random seeds ranging from 2026 to 2055 to ensure comparable initial conditions. Across all 160 experimental configurations, we recorded 24,000 timed allocation calls.

The execution time of each allocation algorithm was measured using \texttt{perf\_counter\_ns()} function. Measurements included workload allocation, random initialization, candidate generation, and evaluation, where applicable. We excluded simulation replay, result validation, and graph generation. For each GPU configuration, workload size, and thermal control scenario, we collected 300 timing measurements per method across the ten temperature cases. We calculated the mean, median, and 95th percentile (P95).

For each allocation method $a$, the median simulated maximum completion time was calculated across 30 trials for each temperature case. The ten resulting medians were then averaged to obtain the mean maximum completion time $\overline{M}_a$.

The percentage reduction in execution time achieved by the greedy algorithm compared with uniform allocation was calculated as Eq. \eqref{eq:time_saved}.

\begin{equation}
\mathrm{Time~Saved~(\%)}=
\frac{\overline{M}_{\mathrm{U}}-\overline{M}_{\mathrm{G}}}
{\overline{M}_{\mathrm{U}}}\times100
\label{eq:time_saved}
\end{equation}
where $\overline{M}_{\mathrm{U}}$ and $\overline{M}_{\mathrm{G}}$ represent the mean completion time of uniform allocation and the greedy algorithm, respectively.
To include the time required to predict GPU completion times and distribute the workload, the total estimated completion time for method $a$, temperature case $c$, and trial $r$ is calculated as shown in Eq. \eqref{eq:total}.

\begin{equation}
 L_{a,c,r}=M_{a,c,r}+\frac{A_{a,c,r}+I_a S_c}{1000}
 \label{eq:total}
\end{equation}
where $M_{a,c,r}$ represents the simulated execution time of the GPU in seconds, $A_{a,c,r}$ represents the measured workload allocation time in milliseconds, and $S_c$ represents the time required to calculate and store the predicted completion times for each GPU over all possible numbers of assigned GEMM tasks, measured in milliseconds. The indicator $I_a$ is set to one for greedy, GA, and PSO, since these methods require a prediction table, and zero for uniform and thermal headroom allocation.

For each allocation method, we calculated the median total completion time in 30 trials for each temperature case. We then averaged the ten median values to obtain the mean total completion time $\overline{L}_a$. The net time saved by the greedy algorithm was calculated by subtracting its mean total completion time from that of the uniform allocation.

\begin{equation}
\mathrm{Net~Time~Saved}=
\overline{L}_{\mathrm{U}}-\overline{L}_{\mathrm{G}}
\label{eq:net_saved}
\end{equation}

A positive value indicates that the reduction in GPU execution time exceeds the additional computational overhead of prediction and workload allocation. The model assumes that planning and execution occur sequentially, GPU temperatures remain unchanged during planning, and data transfer and kernel launch times are excluded.

\subsection{Maximum Junction Temperature Limit}

Each simulated GPU operates at 758~MHz until its die temperature reaches the maximum junction temperature of $T_{\max}=95\,^{\circ}\mathrm{C}$. The GPU then pauses computation, reduces its clock frequency to 324~MHz, and consumes 16~W. Once the die temperature drops to 89~\degC{}, the GPU resumes computation at 758~MHz.

We record the total batch completion time, the highest temperature reached, and the total time spent cooling across all GPUs. In the simulation, a GPU can pause mid-GEMM task. Implementing this approach on physical GPUs would require dividing the computation into smaller steps that allow execution to pause and resume safely.

\subsection{Thermal Throttling Zone}

The second controller gradually reduces the GPU clock frequency as the die temperature reaches 90, 91, 92, and 93~\degC{}, as shown in Table~\ref{tab:clock}. At each temperature threshold, the clock frequency decreases to 705, 666, 640, and 614~MHz, respectively. The GPU returns to the previous clock frequency once its temperature drops 2~\degC{} below the corresponding threshold.

The GPU still pauses the computation at 95~\degC{} and resumes at 89~\degC{}. We record the percentage of active computation time that each GPU operates below 758~MHz, excluding cooling pauses.

The initial throttling threshold of 90~\degC{} is based on the Tesla K20m observations reported by K\"ohler~\cite{koehler}. The remaining temperature thresholds are assumed for the simulation. The model combines parameters from the Tesla K20c and K20m and does not represent the exact thermal control settings implemented by NVIDIA.

\section{Results and Discussion}

Table~\ref{tab:results} compares the batch completion times of all five workload allocation methods. Each reported completion time is the average of the median execution times across ten initial temperature cases. The percentage of time saved compares greedy with uniform allocation and excludes planning time. The net time saved includes the time required to generate the prediction table and allocate the workload, as defined in Eq.~\eqref{eq:net_saved}. Positive values indicate that greedy reduces the overall completion time.

At an average of 60 GEMM tasks per GPU, greedy reduced the mean batch completion time compared with uniform allocation across all four GPU configurations. The reductions ranged from 3.41\% to 3.59\% under the hard limit and from 2.38\% to 2.56\% under thermal throttling. With a fixed batch of 300 tasks, both methods achieved the same execution time on 20 and 200 GPUs.

\subsection{Maximum Junction Temperature Limit}

\begin{figure}[h]
\centering
\includegraphics[width=\columnwidth]{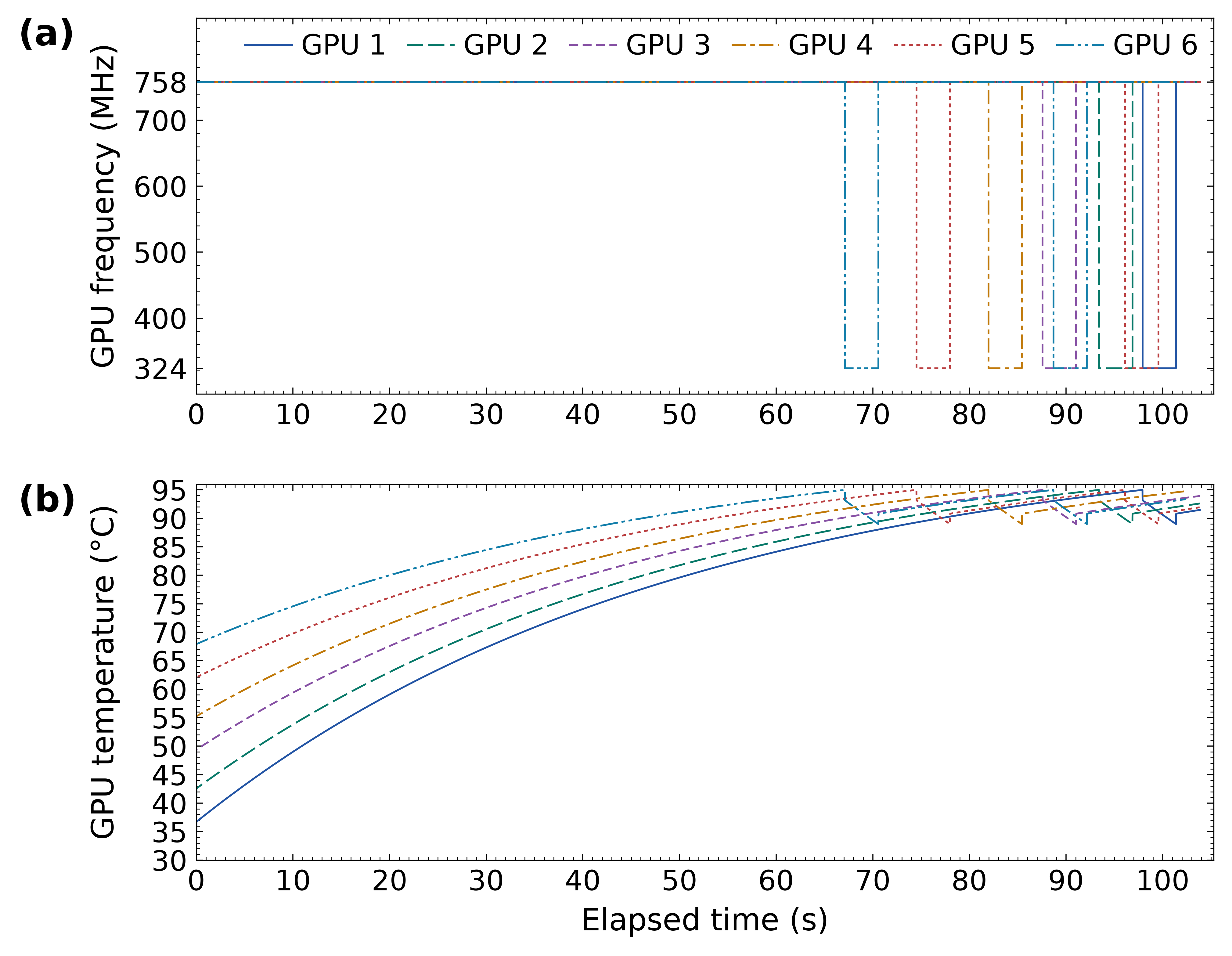}
\caption{GPU clock frequency with different (a) die temperature (b) under the hard limit in C01.}
\label{fig:hardC01}
\end{figure}

\begin{figure}[h]
\centering
\includegraphics[width=\columnwidth]{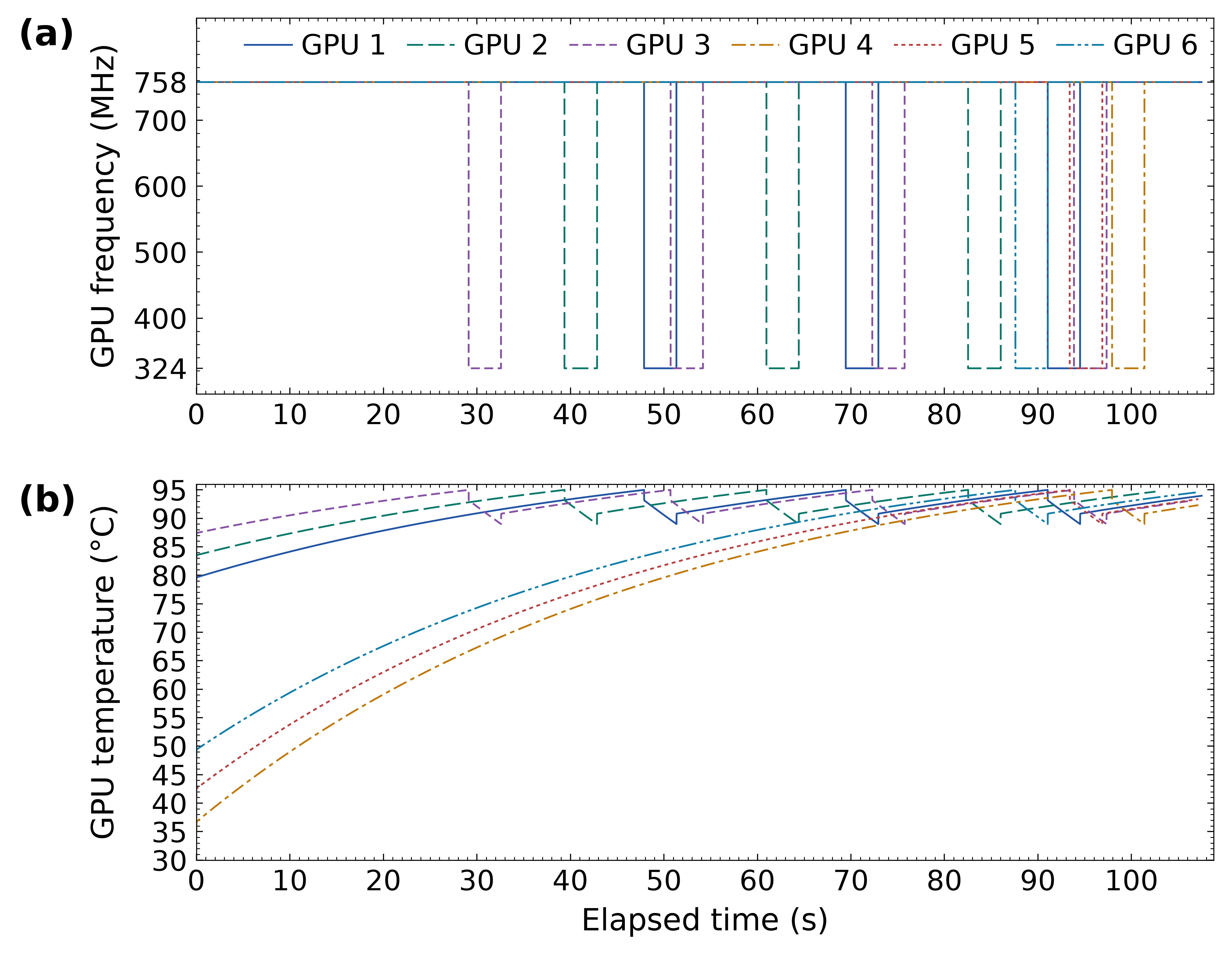}
\caption{GPU clock frequency with different (a) die temperature (b) under the hard limit in C08.}
\label{fig:hardC08}
\end{figure}

\begin{figure}[h]
\centering
\includegraphics[width=\columnwidth]{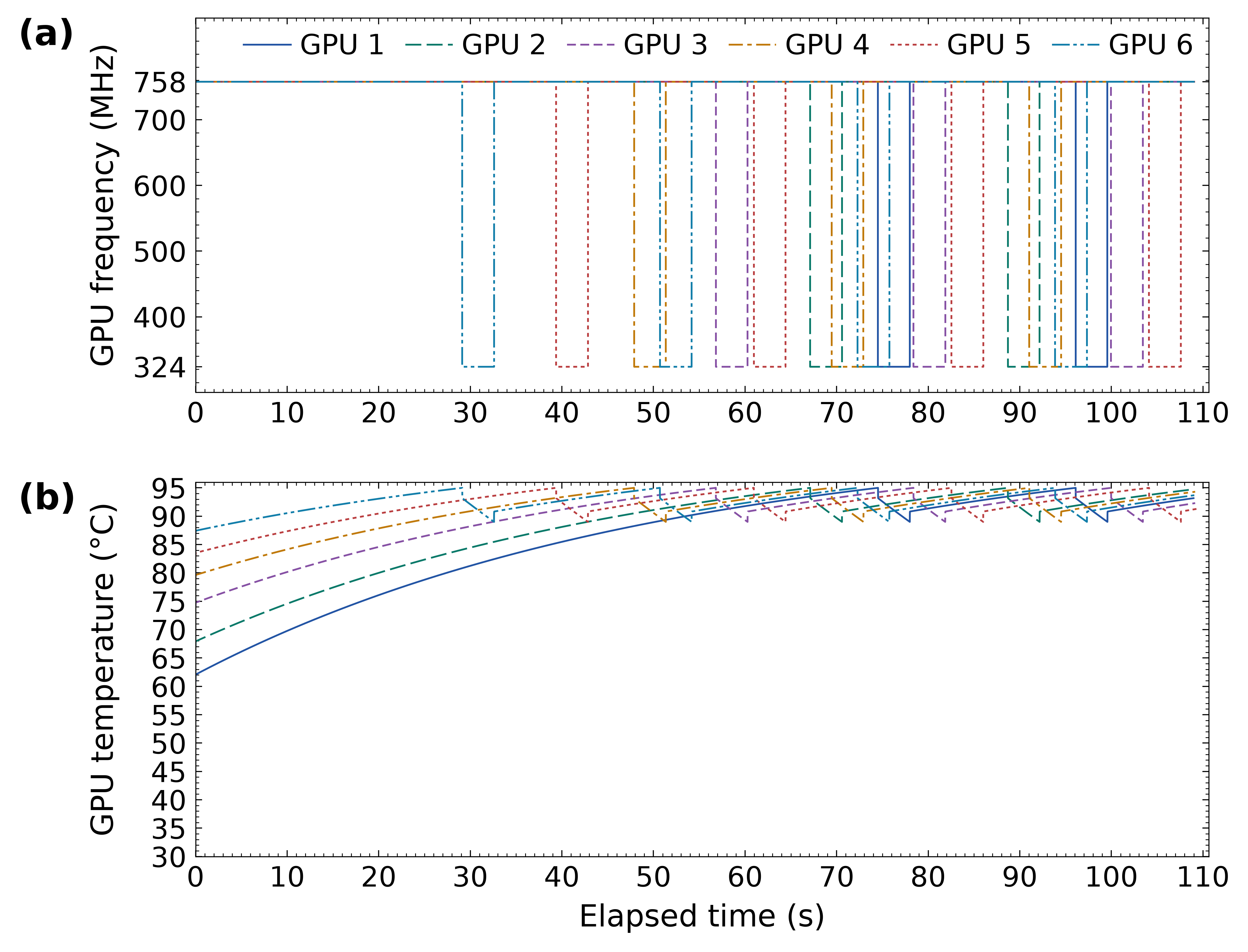}
\caption{GPU clock frequency with different (a) die temperature (b) under the hard limit in C05.}
\label{fig:hardC05}
\end{figure}

Figs.~\ref{fig:hardC01} - \ref{fig:hardC05} show the six GPUs processing 360 GEMM tasks under greedy allocation at different initial temperatures. Each drop to 324~MHz in panel~(a) marks a cooling pause as the die temperature reaches 95~\degC{} in panel~(b).

With six GPUs and 360 GEMM tasks, greedy reduced the mean makespan by 3.49\%, from 111.232~s under uniform allocation to 107.345~s. After accounting for planning time, the mean net time saved was 3.878~s. Greedy completed the batch faster than uniform allocation in all ten cases. Under both allocation methods, the GPUs reached the maximum junction temperature of 95~\degC{} and averaged 45.78~GPU-seconds of cooling per batch. We counted simultaneous cooling pauses for each GPU separately. Greedy reduced the average time difference between the first and last GPU to finish from 8.67 to 2.49~s.

Warmer GPUs reached the temperature limit sooner. In C01, GPUs~1 - 6 started at 35, 41, 48, 54, 61, and 67~\degC{}, respectively (Fig.~\ref{fig:hardC01}). GPU~6 paused first at 67.11~s, while GPU~1 ran for 97.91~s before its first pause. The six GPUs paused eight times in total and finished the batch in 104.036~s.

In C05, the initial die temperatures were 61, 67, 74, 79, 83, and 87~\degC{} in GPU order (Fig.~\ref{fig:hardC05}). Greedy assigned 62, 62, 60, 60, 58, and 58 tasks, respectively. GPU~6 paused after 29.12~s. The six GPUs paused 18 times in total, and the last two GPUs finished together at 109.328~s.

\begin{figure}[h]
\centering
\includegraphics[width=\columnwidth]{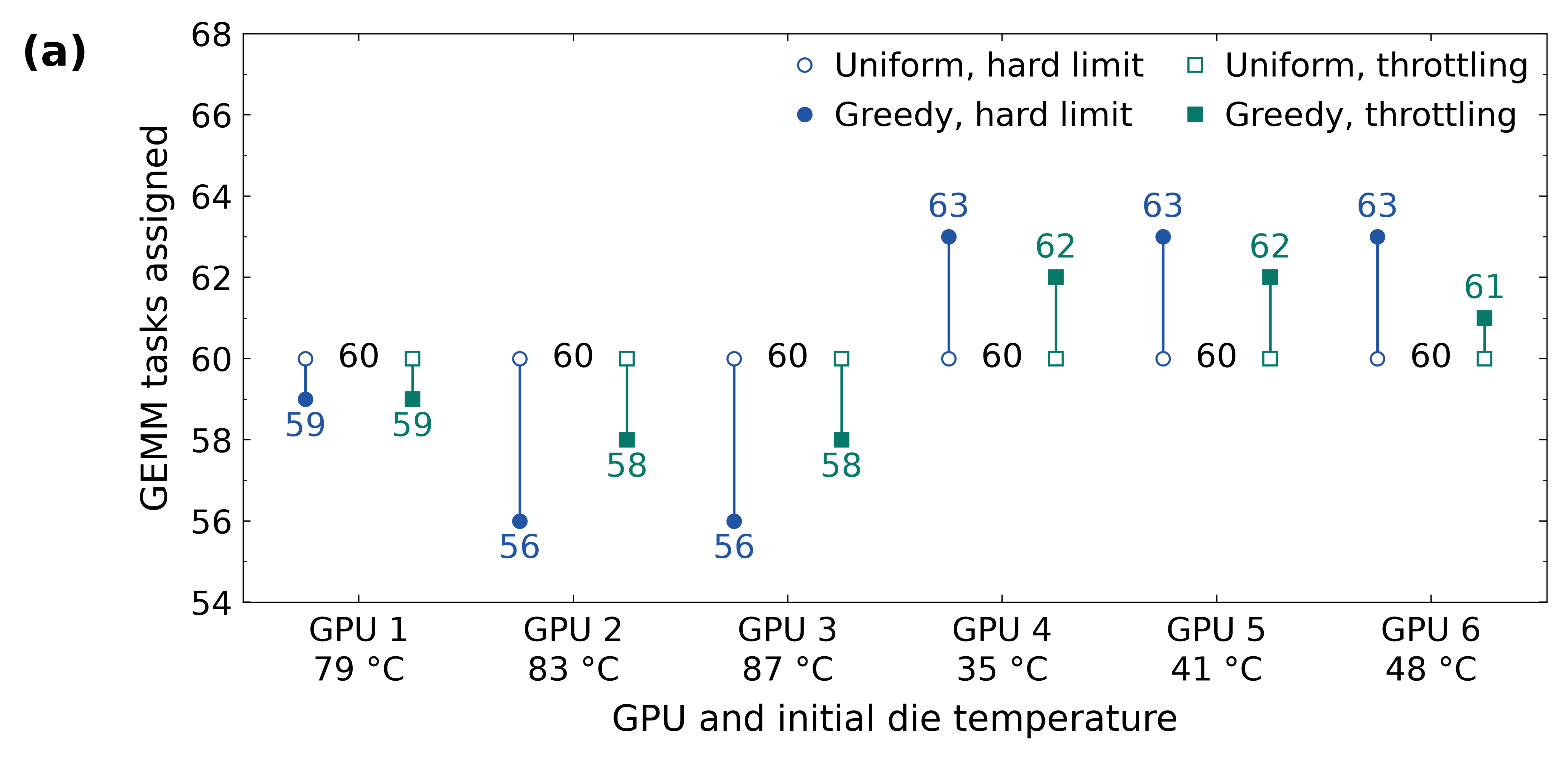}
\caption{GEMM task counts and GPU completion times for uniform and greedy allocation in C08.}
\label{fig:allocation_C08}
\end{figure}

In C08, GPUs~1 - 6 started at 79, 83, 87, 35, 41, and 48~\degC{}, respectively (Fig.~\ref{fig:hardC08}). Fig.~\ref{fig:allocation_C08} compares the task counts and completion times under uniform and greedy allocation for both thermal control methods. Under the hard limit, uniform allocation assigned 60 tasks to each GPU. GPUs~4 - 6 finished in 102.213~s, while GPUs~2 and~3 required 112.619~s.

Greedy moved nine tasks from the three warmer GPUs to the three thermal management system GPUs. GPUs~1 - 3 received 59, 56, and 56 tasks, respectively, and GPUs~4 - 6 received 63 tasks each. GPU~3 paused first and cooled four times but finished before GPU~1. GPU~1 finished last at 107.505~s, reducing the batch completion time by 5.114~s.

\begin{table}[H]
\centering
\caption{Batch completion times and time saved in C08.}
\label{tab:batch_time_C08}
\footnotesize
\renewcommand{\arraystretch}{1.2}

\begin{tabular*}{\columnwidth}{@{\extracolsep{\fill}}lrrr@{}}
\toprule
\textbf{Batch time (s)} & \textbf{Uniform} & \textbf{Greedy} & \textbf{Saved} \\
\midrule
Hard limit & 112.619 & 107.505 & \textbf{5.114} \\
Throttling & 109.378 & 105.613 & \textbf{3.765} \\
\bottomrule
\end{tabular*}
\end{table}

Allocating thermal headroom gave GPU~4 nearly twice as much work as greedy. GPU~4 started at 35~\degC{} and received 110 tasks. GPU~3 started at 87~\degC{} and received only 14. GPU~4 paused five times and finished last at 198.375~s. GPU~3 had already finished at 23.040~s.

\subsection{Thermal Throttling Zone}

\begin{figure}[h]
\centering
\includegraphics[width=\columnwidth]{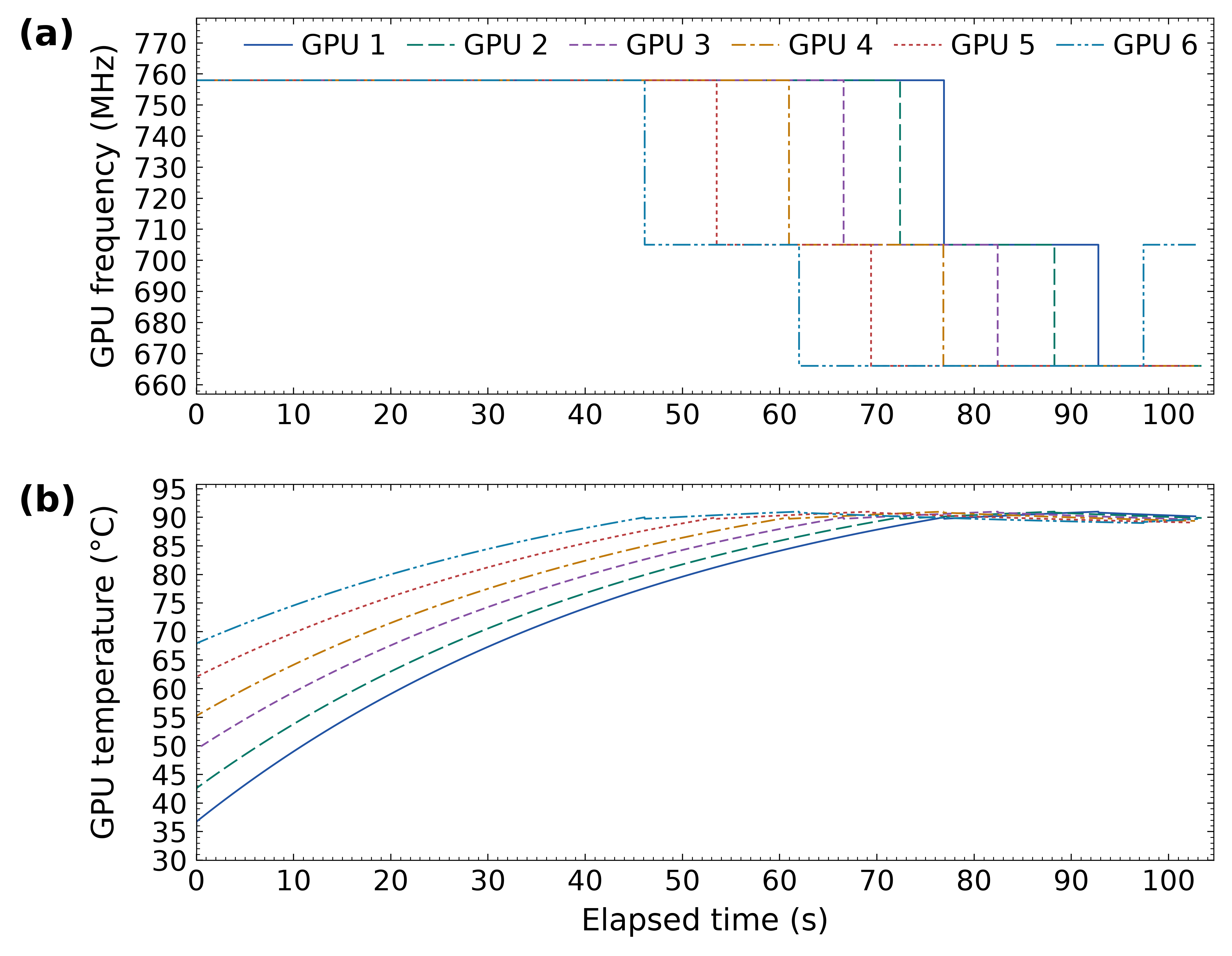}
\caption{GPU clock frequency with different (a) die temperature (b) under thermal throttling in C01.}
\label{fig:throttleC01}
\end{figure}

\begin{figure}[h]
\centering
\includegraphics[width=\columnwidth]{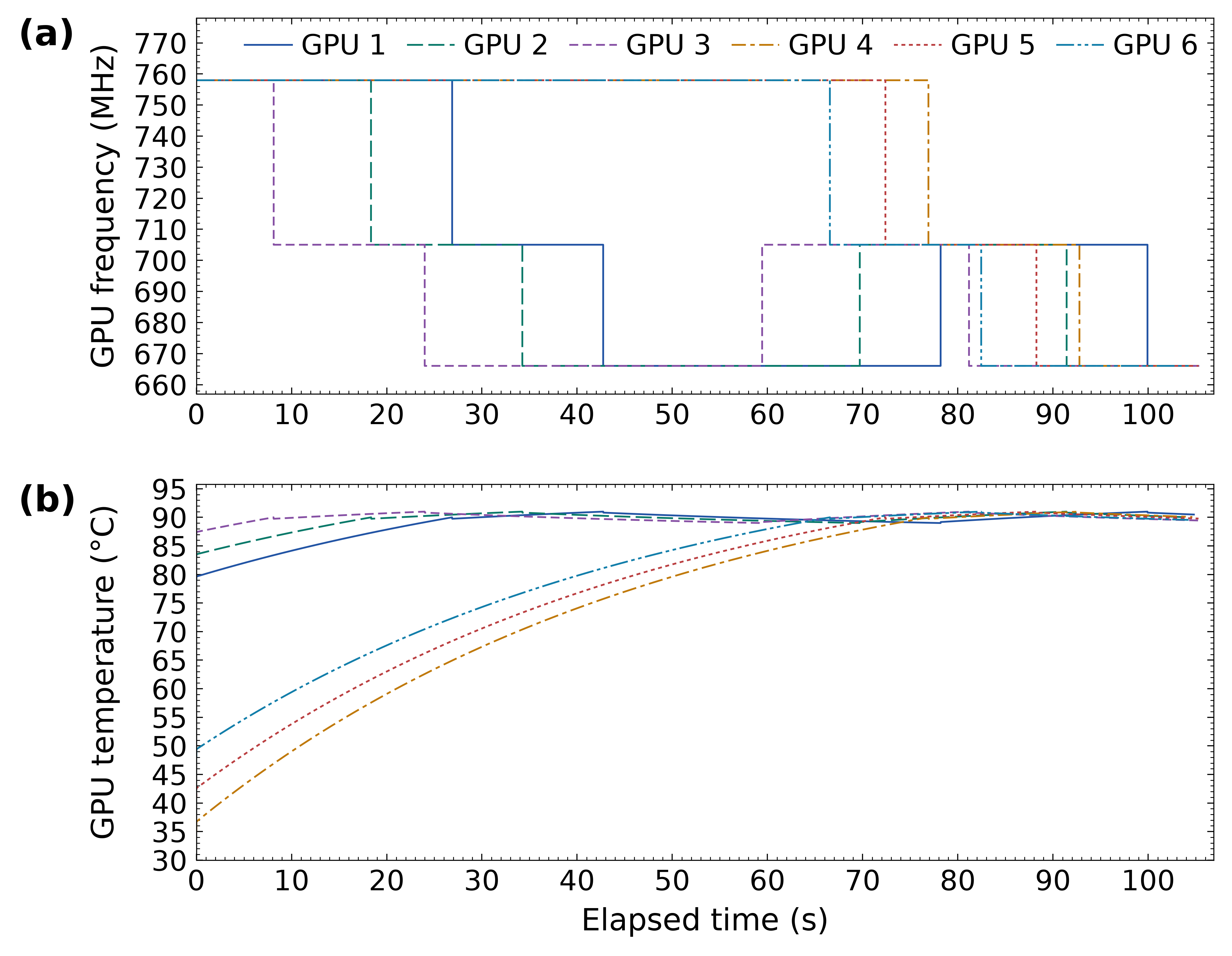}
\caption{GPU clock with different (a) die temperature (b) under thermal throttling in C08.}
\label{fig:throttleC08}
\end{figure}

\begin{figure}[h ]
\centering
\includegraphics[width=\columnwidth]{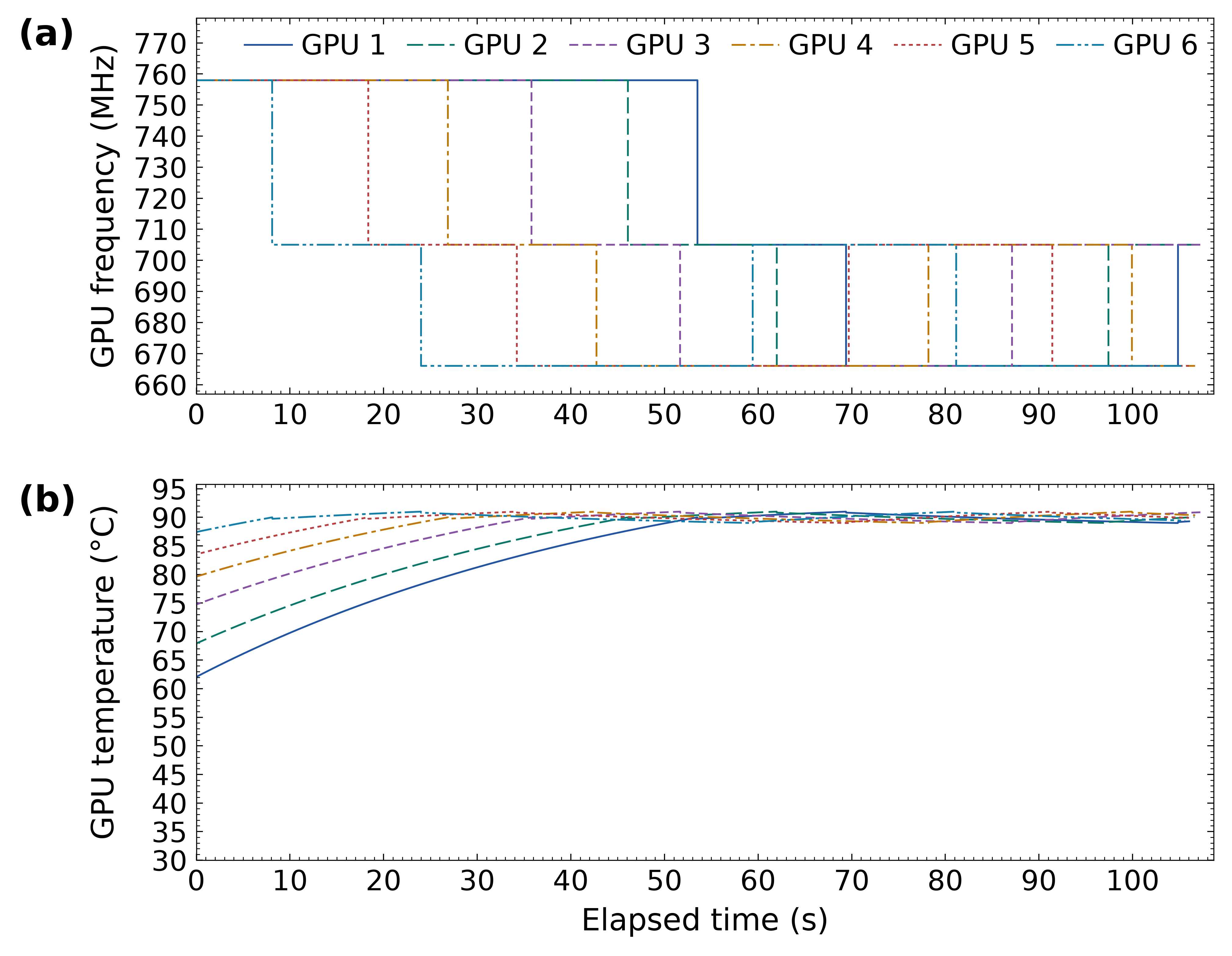}
\caption{GPU clock with different (a) die temperature (b) under thermal throttling in C05.}
\label{fig:throttleC05}
\end{figure}

Figs.~\ref{fig:throttleC01} - \ref{fig:throttleC05} show the same three cases under thermal throttling. Greedy again distributed 360 GEMM tasks across six GPUs.

With six GPUs and 360 GEMM tasks, greedy reduced the mean makespan by 2.56\%, from 108.129~s under uniform allocation to 105.363~s. After accounting for planning time, the mean net time saved was 2.762~s. In all ten temperature cases, the peak die temperature under greedy allocation was 91~\degC{}. The GPUs continued computing at 705 or 666~MHz after reducing their clock frequencies from 758~MHz. No GPU entered the 640 or 614~MHz states or required a cooling pause.

In C01, GPU~6 reduced its clock frequency at 46.10~s, while GPU~1 ran at 758~MHz until 76.90~s (Fig.~\ref{fig:throttleC01}). Across the six GPUs, 39.0\% of active computation time was spent below 758~MHz. The batch finished in 103.403~s.

In C08, GPU~3 reduced its clock frequency at 8.11~s, while GPU~4 maintained 758~MHz until 76.90~s (Fig.~\ref{fig:throttleC08}). Greedy assigned 59, 58, 58, 62, 62, and 61 tasks to GPUs~1 - 6, respectively. The GPUs spent 57.2\% of their active time below 758~MHz and finished the batch in 105.613~s.

Compared with uniform allocation, greedy moved five tasks from the warmer GPUs to the cooler GPUs in C08 (Fig.~\ref{fig:allocation_C08}). The gap between the first and last GPU to finish fell from 8.51 to 1.47~s. Both allocations accumulated 359.52~GPU-seconds below 758~MHz. GPU~3 finished last under both allocations but completed its smaller workload 3.765~s sooner with greedy.

In C05, greedy assigned 61, 61, 61, 60, 59, and 58 tasks to GPUs~1 - 6, respectively (Fig.~\ref{fig:throttleC05}). All six GPUs reduced their clock frequencies within the first 54~s. Unlike C08, in which three GPUs started below 50~\degC{}, all six GPUs in C05 started above 60~\degC{}. The GPUs in C05 spent 70.4\% of their active time below 758~MHz and completed the batch in 107.374~s.

\subsection{Discussion}

The choice of controller affected both the batch completion time and the percentage of time saved. For 360 tasks on six GPUs, the hard limit produced a larger percentage saving over Uniform. However, greedy finished 1.982~s sooner under throttling because the GPUs continued computing at lower frequencies. For 300 tasks on 20 GPUs, the hard limit was faster. The batch ended before the first cooling pause, while some GPUs had already reduced their clock frequencies under throttling.

The effectiveness of workload redistribution depended on the batch size and the number of GPUs. With 300 tasks on ten GPUs, greedy saved 5.58\% under the hard limit and 3.30\% under throttling; with 20 GPUs, Uniform assigned 15 tasks to each device. These tasks took 24.686~s at full frequency, less than the earliest hard limit pause at 29.12~s. Under throttling, even the slowest GPU completed its 15 tasks within 26.057~s. Assigning a sixteenth task to another GPU would require at least 26.332~s, even at full frequency. Therefore, redistributing the workload provided no additional benefit.

With 200 GPUs and 300 tasks, at least one GPU must complete two tasks. Uniform and greedy both achieved the minimum possible completion time of 3.291~s. Greedy required an additional 8~ms for planning under the hard limit and 5~ms under throttling. With 12,000 tasks, greedy saved 3.516~s and 2.482~s, respectively, after accounting for planning time.

\begin{figure}[h]
\centering
\includegraphics[width=\columnwidth]{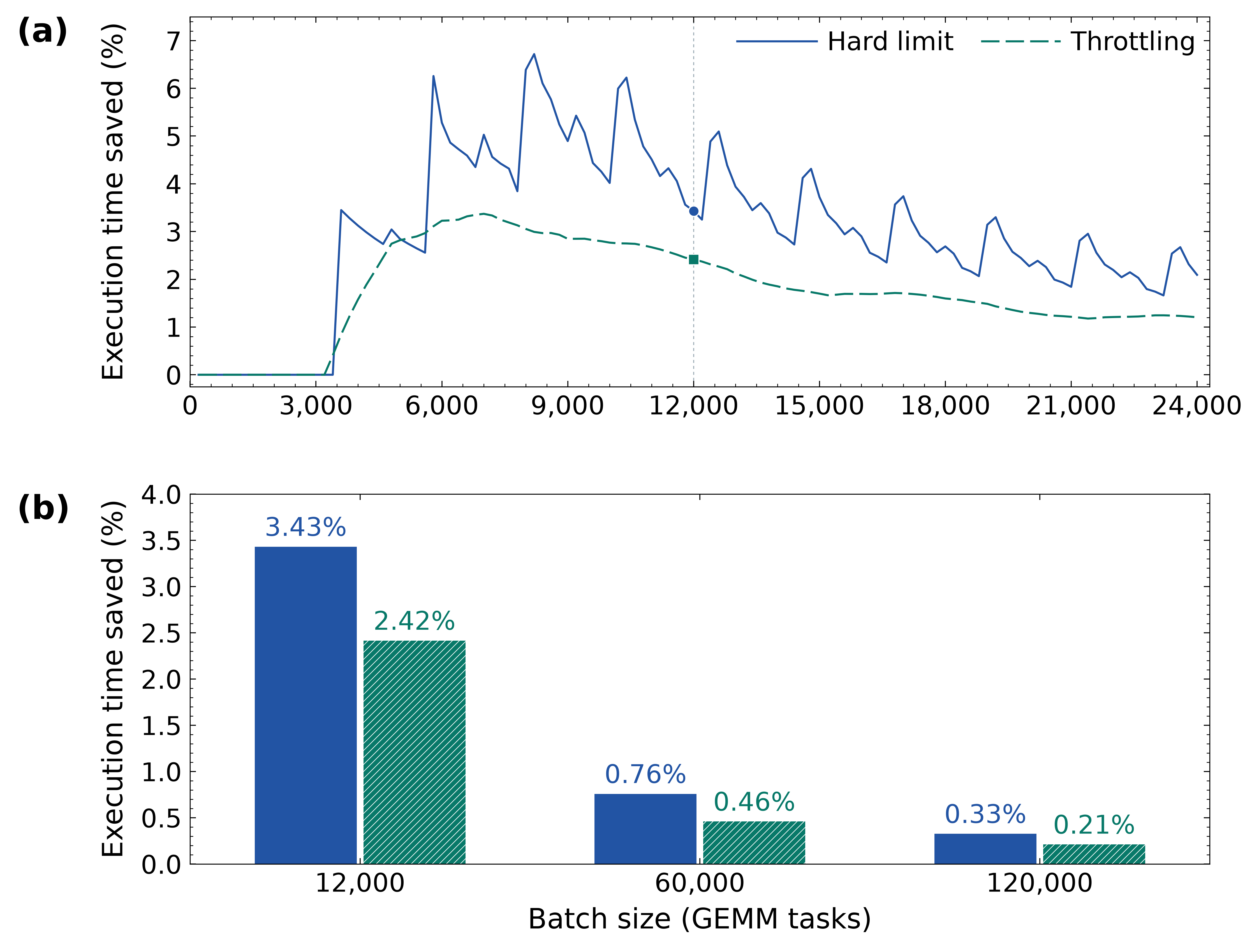}
\caption{Greedy's execution (a) time savings by batch size (b) time saving at three batch sizes.}
\label{fig:batch_sweep_200}
\end{figure}

Fig.~\ref{fig:batch_sweep_200} shows the percentage of execution time saved by greedy relative to uniform allocation on 200 GPUs. These percentages exclude planning time. The smallest tested batches that showed an improvement contained 3,600 tasks under the hard limit and 3,400 tasks under throttling. At each batch size, greedy improved execution time in six of the ten temperature cases.

Table~\ref{tab:planning} reports the median allocation time over 300 calls per method and configuration. These times exclude prediction table generation. With 360 tasks on six GPUs, GA and PSO matched greedy's makespan in all 300 trials per controller but took longer to allocate the tasks. With 1,200 tasks on 20 GPUs, GA achieved the minimum makespan in 31 hard-limit trials and 15 throttling trials. PSO achieved the minimum makespan in two and zero trials, respectively. With 12,000 tasks on 200 GPUs, both methods matched Uniform's mean makespan under the computational budget of 3,200 candidate evaluations per trial.

\begin{table}[!htbp]
\caption{Median allocation time in milliseconds for each method.}
\label{tab:planning}
\centering
\footnotesize
\setlength{\tabcolsep}{3pt}
\renewcommand{\arraystretch}{1.12}
\begin{tabular*}{\columnwidth}{@{\extracolsep{\fill}}lrrrr@{}}
\toprule
& \multicolumn{2}{c}{6 GPUs, 360 tasks} & \multicolumn{2}{c}{200 GPUs, 12,000 tasks}\\
\cmidrule(lr){2-3}\cmidrule(l){4-5}
Method & Hard limit & Throttling & Hard limit & Throttling\\
\midrule
Uniform & 0.005 & 0.005 & 0.027 & 0.027\\
Headroom & 0.028 & 0.028 & 0.123 & 0.118\\
Greedy & 0.223 & 0.224 & 10.010 & 9.936\\
GA & 7.249 & 7.365 & 32.267 & 29.578\\
PSO & 4.928 & 4.960 & 50.142 & 48.613\\
\bottomrule
\end{tabular*}
\end{table}

\begin{figure}[h]
\centering
\includegraphics[width=\columnwidth]{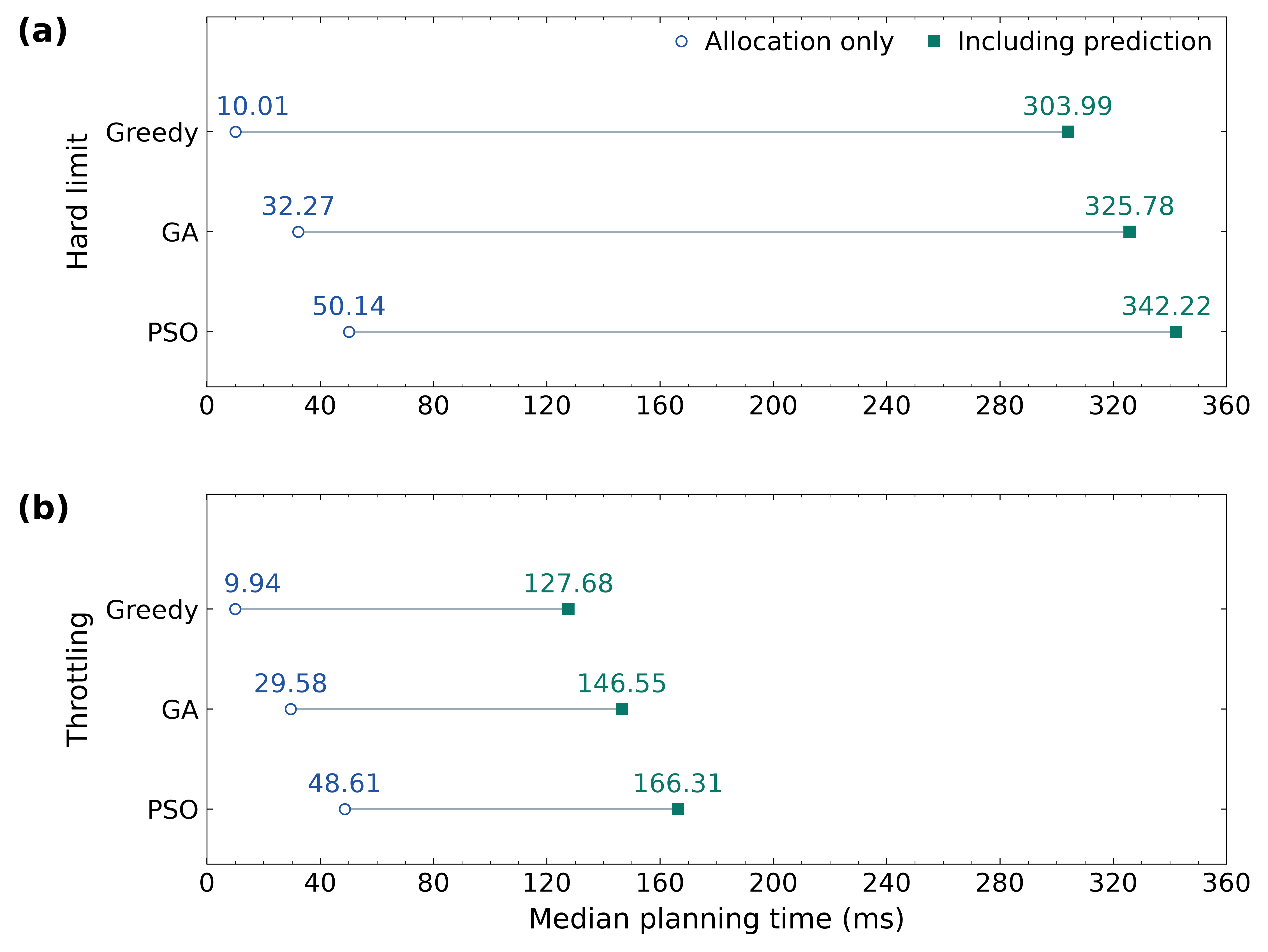}
\caption{Median planning time with and without prediction table generation with (a) hard limit, and (b) throttling.}
\label{fig:planning_cost_200}
\end{figure}

Fig.~\ref{fig:planning_cost_200} compares median planning times for 12,000 GEMM tasks on 200 GPUs with and without prediction table generation. Building the table accounted for most of the planning time. For greedy, including this step increased the median from 10.01 to 303.99~ms under the hard limit and from 9.94 to 127.68~ms under thermal throttling. Each median covers 300 trials per controller. The net savings in Table~\ref{tab:results} use the mean of ten case medians. Computing completion times only as needed could reduce the cost of generating the table.

\begin{figure}[h]
\centering
\includegraphics[width=\columnwidth]{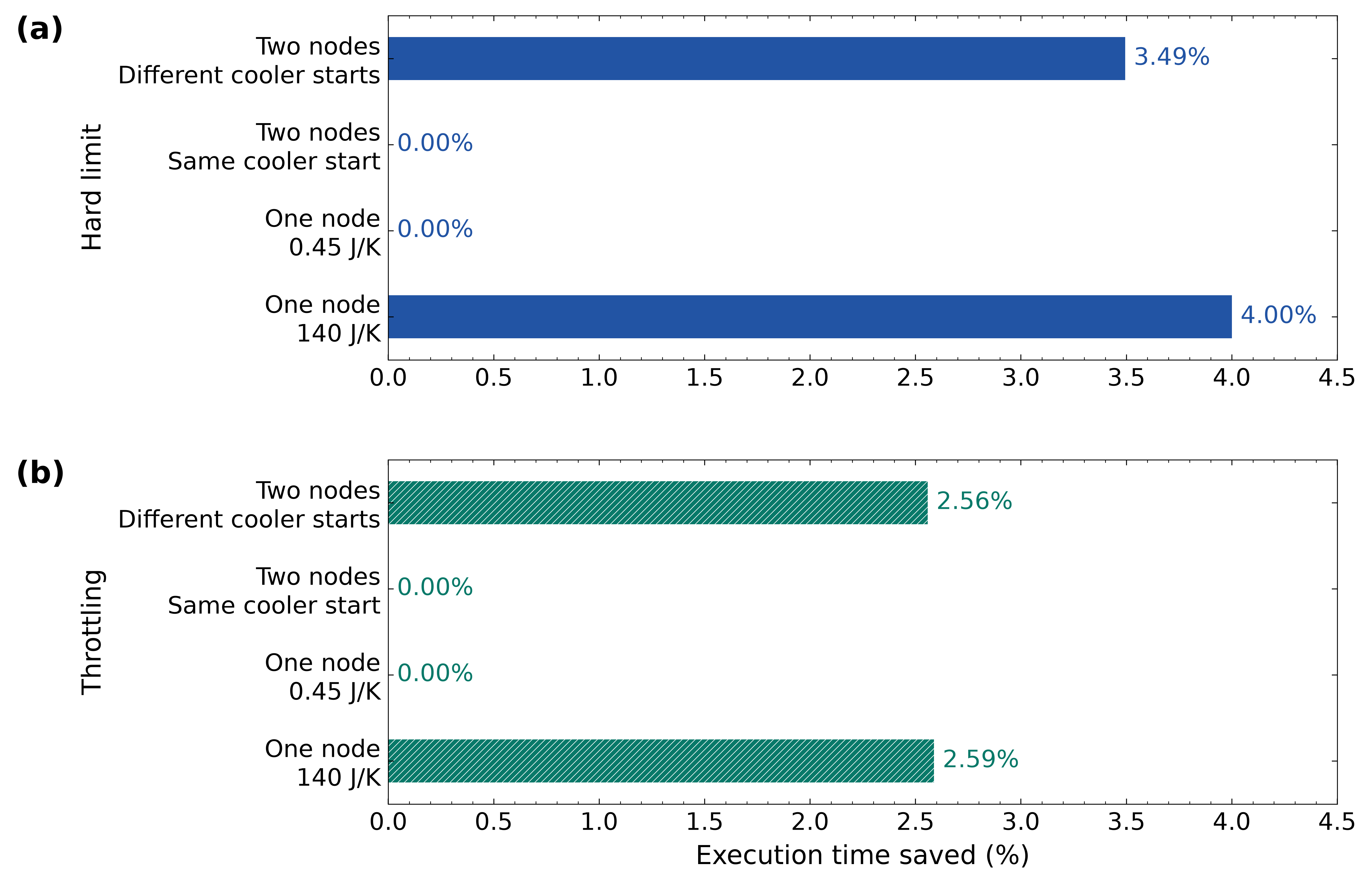}
\caption{Execution time savings across thermal models and initial cooling conditions with (a) hard limit, and (b) throttling.}
\label{fig:initial_cooling_state}
\end{figure}

Fig.~\ref{fig:initial_cooling_state} compares greedy's execution time savings relative to uniform allocation across four thermal model configurations for 360 tasks on six GPUs. In the two-node model, setting the same initial thermal management system temperature for all six GPUs eliminated greedy's advantage in all ten cases under both controllers. The initial die temperatures still differed. The die responds within milliseconds, while the thermal management system retains its initial temperature effect for tens of seconds.

In the single-node model, both methods gave the same completion times at 0.45~J/K. At 140~J/K, greedy saved 4.00\% under the hard limit and 2.59\% under thermal throttling.

Total thermal resistance also influenced the effectiveness of workload redistribution. With the maximum junction temperature fixed at 95~\degC{}, increasing the total thermal resistance from 0.3285 to 0.4015~K/W increased greedy's percentage savings over Uniform from 1.00\% to 5.80\% under the hard limit. However, greedy's mean batch completion time also increased from 99.897 to 116.667~s. These results indicate that a higher percentage improvement over Uniform does not necessarily lead to shorter overall completion time. Under thermal throttling, the percentage savings ranged from 1.55\% to 2.93\% across the tested thermal resistance values.

The simulation results have several limitations. The predictive scheduler and the simulator used the same thermal model, which excluded potential differences between predicted and actual GPU temperatures. The 200 GPU experiments repeated six initial temperature profiles and assumed that each GPU had an independent cooling system. In physical systems, shared cooling infrastructure, power limitations, and temperature prediction errors can affect GPU performance and workload distribution. Further hardware experiments are required to evaluate the effectiveness of the proposed scheduler under these operating conditions.

\section{Conclusion}

This study evaluates temperature-based predictive workload allocation for independent GEMM tasks under a maximum junction temperature limit and thermal throttling. For workloads averaging 60 GEMM tasks per GPU, the greedy algorithm reduced the simulated batch completion time by 3.41\% - 3.59\% under the hard limit and 2.38\% - 2.56\% under thermal throttling compared with uniform allocation.

With 12,000 GEMM tasks distributed across 200 GPUs, greedy saved 3.516~s under the hard limit and 2.482~s under thermal throttling after accounting for prediction and workload allocation time. For smaller workloads, uniform allocation achieved the same completion time with lower computational overhead.
The initial temperature of the thermal management system also influenced the effectiveness of workload redistribution. In the six-GPU experiment with 360 GEMM tasks, assigning identical initial temperatures to all thermal management systems eliminated greedy's performance advantage under both thermal control methods.
Future work will focus on hardware validation, temperature prediction accuracy, and the effects of shared cooling systems, memory constraints, and data transfer costs.

\IEEEtriggeratref{24}
\bibliographystyle{IEEEtran}
\bibliography{references}

\end{document}